\documentclass[11pt,a4paper]{article}
\usepackage[T1]{fontenc}
\usepackage{lmodern,microtype}
\AtBeginDocument{%
  \DeclareFontShape{T1}{lmr}{m}{scit}{<->ssub*lmr/m/scsl}{}%
  \DeclareFontShape{T1}{lmr}{bx}{sc}{<->ssub*cmr/bx/sc}{}}
\usepackage[margin=28mm]{geometry}
\usepackage{amsmath,amssymb,amsthm}
\usepackage{bm}
\usepackage{float}
\usepackage[numbers,sort&compress]{natbib}
\usepackage{xcolor}
\definecolor{link}{RGB}{29,67,103}
\usepackage{tikz}
\usetikzlibrary{arrows.meta}
\definecolor{figureViolet}{HTML}{735F82}
\tikzset{
  tuple diagram/.style={font=\small, every node/.append style={text=black}},
  grid edge/.style={draw=black!48, line width=.45pt},
  tree edge/.style={draw=black!58, line width=.5pt},
  marked branch/.style={draw=black, line width=1.4pt, line join=round},
  tree number/.style={circle, draw=black, fill=white, inner sep=0pt, minimum size=15pt},
  figure heading/.style={font=\small\bfseries, inner sep=2pt},
}

\newcommand{\drawthreeleveltree}[3]{%
  \foreach \level in {0,...,3} {
    \pgfmathtruncatemacro{\last}{2^\level-1}
    \foreach \index in {0,...,\last} {
      \coordinate (#1-\level-\index) at ({#2*((\index+.5)/2^\level-.5)},{-#3*\level});
      \ifnum\level>0
        \pgfmathtruncatemacro{\up}{\level-1}
        \pgfmathtruncatemacro{\parentindex}{floor(\index/2)}
        \draw[tree edge] (#1-\up-\parentindex) -- (#1-\level-\index);
      \fi
      \fill[black!65] (#1-\level-\index) circle[radius=1.4pt];
    }
  }
}

\newcommand{\marktreebranch}[4]{%
  \draw[marked branch] (#1-0-0) -- (#1-1-#2) -- (#1-2-#3) -- (#1-3-#4);
  \foreach \level/\index in {0/0,1/#2,2/#3,3/#4}
    \fill (#1-\level-\index) circle[radius=2pt];
}

\newcommand{\foldedsubtree}[1]{%
  \begin{scope}[shift={(#1)}]
    \path[tree edge,fill=black!8] (0,0) -- (-.23,-.28) -- (.23,-.28) -- cycle;
  \end{scope}%
}
\usepackage[colorlinks=true,allcolors=link,pdfusetitle,pdfauthor={Édouard Bonnet}]{hyperref}
\usepackage[capitalise,noabbrev,nameinlink]{cleveref}
\newcommand{\doi}[1]{\href{https://doi.org/#1}{\nolinkurl{#1}}}
\newtheorem{theorem}{Theorem}
\newtheorem{proposition}[theorem]{Proposition}
\newtheorem{lemma}[theorem]{Lemma}
\newtheorem{corollary}[theorem]{Corollary}
\newtheorem{claim}{Claim}[theorem]
\newenvironment{proofclaim}
  {\proof[Proof of the claim]}
  {\endproof}
\DeclareMathOperator{\tw}{tw}
\DeclareMathOperator{\pw}{pw}
\DeclareMathOperator{\td}{td}
\DeclareMathOperator{\cutw}{cutw}
\DeclareMathOperator{\bw}{bw}
\DeclareMathOperator{\val}{val}
\newcommand{\NP}{\mathsf{NP}}
\newcommand{\PP}{\mathsf{P}}
\newcommand{\setcomplement}[1]{\mathpalette\drawcomplementbar{#1}}
\newcommand{\drawcomplementbar}[2]{%
  \vbox{\offinterlineskip\mathsurround=0pt
    \setbox0=\hbox{$#1x$}%
    \hrule height .14\ht0
    \kern -.11\ht0
    \hbox{$#1\bar{#2}$}}}
\title{Constant-Factor Hardness of Treewidth and Related Parameters}

\author{Édouard Bonnet\thanks{This work was supported by the ANR project OPAL (ANR-26-CE48-5754).}\\[.3em]
  \small CNRS, ENS de Lyon, Université Claude Bernard Lyon 1, LIP UMR 5668, Lyon, France\\
  \small \href{mailto:edouard.bonnet@ens-lyon.fr}{\texttt{edouard.bonnet@ens-lyon.fr}}}
\date{}

\begin{document}
\maketitle

\begin{abstract}
We show that for every fixed~$r>1$, it is $\NP$-hard to distinguish cubic bipartite graphs with treedepth and cutwidth at~most~$k$ from those with treewidth greater than~$rk$.
With a~single reduction, we thus rule out a~polynomial-time approximation algorithm within any constant factor for treewidth, pathwidth, treedepth, cutwidth, clique-width, rank-width, mim-width, sim-width, \textsc{Minimum Linear Arrangement} and \textsc{Minimum Bisection}, under \mbox{$\PP \neq \NP$} alone.
The proof leverages OpenAI's hardness result for \textsc{Uniform Sparsest Cut}.
\end{abstract}

\section{Introduction}

Width parameters (such as treewidth, pathwidth, cutwidth, etc.) are important graph invariants in algorithmic and structural graph theory, but their approximability is still fairly poorly understood.
Wu, Austrin, Pitassi, and Liu~\cite{wapl} proved that, under the Small Set Expansion Hypothesis (SSEH), a~graph of small pathwidth is hard to distinguish from one of arbitrarily larger treewidth.
This rules out every constant approximation ratio for both parameters.
However, the SSEH is an open strengthening of the Unique Games Conjecture~\cite[Theorem~1.4]{rs10}.

Under \mbox{$\PP \ne \NP$} alone, inapproximability results were few and far between:
The author ruled out a~factor of $1.00005$ (in particular, a~PTAS) for treewidth~\cite{bonnet}, and together with Neuen and Soko{\l}owski a~factor of $1.0003$ for treedepth~\cite{bns}.
For pathwidth, Bodlaender et al.~\cite{bghk} had ruled out approximation within any fixed \emph{additive} error.
We write $\tw, \pw, \td, \cutw$ for treewidth, pathwidth, treedepth, and cutwidth, respectively.
\cref{sec:prelim} gives their definitions.
We show that any constant-factor approximation for any of these parameters would imply that \mbox{$\PP=\NP$}.
This builds on the recent constant-factor hardness of \textsc{Uniform Sparsest Cut}~\cite{openai}.

\begin{theorem}\label{thm:main}
For every fixed~$r>1$, given a~cubic bipartite graph~$G$ and a~positive integer~$k$, it is $\NP$-hard to distinguish $\max\{\td(G),\cutw(G)\}\leqslant k$ from $\tw(G)>rk$.
\end{theorem}

Since $\tw(G) \leqslant \pw(G) \leqslant \td(G)-1$ and $\pw(G) \leqslant \cutw(G)$, \cref{thm:main} gives the claimed hardness for each of the four parameters.
The reduction is deterministic, and the produced graphs are simple and unweighted.
Computing cutwidth exactly was previously known to be~$\NP$-hard on subcubic graphs~\cite{ms}, as was computing treewidth on cubic graphs~\cite{cubic} (without any approximation gaps).

\begin{corollary}\label{cor:layouts}
For every fixed~$r>1$, it is $\NP$-hard on cubic bipartite graphs to approximate branchwidth, carving-width, \textsc{Minimum Bisection}, or \textsc{Minimum Linear Arrangement} within a~factor of~$r$.
The same holds for rank-width, mim-width, sim-width, clique-width, and boolean-width, as well as for the linear variant of each.
\end{corollary}

Among the problems in~\cref{cor:layouts}, the previous multiplicative gaps we know of under~\mbox{$\PP\ne\NP$} alone concern mim-width, sim-width, and their linear variants.
Bergougnoux, Bonnet, and Duron~\cite{bbd} proved it $\NP$-hard to distinguish linear mim-width at~most~$1211$ from sim-width at~least~$1216$.
The results of Dupr{\'e} la Tour, Lafond, and Ndiaye~\cite{dln} rule out factors below~$3/2$ for mim-width and linear mim-width, and below~$2$ for sim-width and linear sim-width.

S{\ae}ther and Vatshelle~\cite[Corollary~4]{sv} state that mim-width admits no polynomial-time constant-factor approximation unless~\mbox{$\NP=\mathsf{ZPP}$}.
For \textsc{Minimum Linear Arrangement}~\cite{ambuhl} and \textsc{Minimum Bisection}~\cite{khot}, a~PTAS was ruled out under~$\NP\not\subseteq\bigcap_{\epsilon>0}\mathsf{BPTIME}(2^{n^\epsilon})$.
Under SSEH, every constant factor was ruled out for both problems~\cite{rst,wapl}, as well as for branchwidth, carving-width, rank-width, clique-width, boolean-width, and mim-width~\cite{yamazaki}.
Yamazaki's proof also gives the gaps for linear rank-width, linear clique-width, linear boolean-width, and linear mim-width, since one vertex order witnesses all four upper bounds in the yes case.

\paragraph{The reduction.}
The starting point of the reduction is a~reweighting of the hard \textsc{Uniform Sparsest Cut} instances~\cite{openai}.
We call $J$ such an instance, and $h$ the gap parameter (which can be set to any positive integer).
The reweighting bounds the total edge weight of $J$ in terms of $h$ alone.
Our task is to transform $J$ so that \emph{one} balanced cut of small weight implies a~recursive split into a~full \emph{carving-decomposition} (i.e., a binary tree whose leaves are in one-to-one correspondence with the vertices of the graph) where relatively few edges exit any subset formed by the leaves of a~rooted subtree. 
The reduction simply consists of taking a~Cartesian power $J^{\square d}$ of~$J$.
Then every vertex is replaced by a~subcubic expander, and vertex gadgets are linked in a~way that produces a~bipartite cubic graph.

For positive instances, the recursive split naturally comes from applying the sparse cut coordinate by coordinate.
At each step, the edge weight crossing between two siblings decreases geometrically, so the \emph{sum} of edge cuts along \emph{an entire branch} is controlled.
After all~$d$ coordinate splits, the edges within each remaining set have total weight at~most~$1$, so we may refine each set arbitrarily.
This property means that the left-to-right order on the leaves of the carving-decomposition witnesses bounded cutwidth.
A~witness of low treedepth can also readily be built.

For negative instances, every cut with a~fraction~$p$ of the vertices on one side has weight at~least~$hp(1-p)$, both in~$J$ and in its power~\cite[Theorem~5]{bonsma}.
To show that, fix any cut $(S,\setcomplement{S})$ in the power, and morph a~tuple (i.e., vertex of the power) in $S$ to another tuple in $\setcomplement{S}$ by changing one coordinate at a~time.
The first time we move into $\setcomplement{S}$, all the coordinates but, say, the $i$th are fixed to $X=(a_1, \ldots, a_{i-1}, \bullet, a_{i+1}, \ldots, a_d)$.
Note that $X$ induces a~copy of~$J$ and we just moved from one side of the cut to the other in the projection of $(S,\setcomplement{S})$ over~$X$.
Thus this cut in the Cartesian power also has weight at~least~$hp(1-p)$.
The absence of a~sparse cut in the Cartesian power implies a~lower bound on the treewidth of the eventual bipartite cubic graph.

Our cubic bipartite instances also give hardness for \textsc{Interval Graph Completion}, since on cubic graphs the minimum number of edges in an interval supergraph is within a~factor of~$3$ of the \textsc{Minimum Linear Arrangement} cost~\cite[Section~1.5]{wapl}.
An~$r$-approximation for the number of added edges would give the same guarantee for the total after adding~$|E(G)|$ to both the computed cost and the optimum.

\paragraph{Related work.}
As a~function of the optimum~$\text{OPT}$, the best known polynomial-time approximation ratio for treewidth is~$O(\sqrt{\log\text{OPT}})$, due to Feige, Hajiaghayi, and Lee~\cite{fhl}.
Branchwidth and carving-width admit the same approximation ratio in terms of their respective optima.
For branchwidth this follows from its comparison with treewidth~\cite{rs}, and for carving-width from approximating the treewidth of the line graph~\cite{hw}.
Groenland et al.~\cite{gjnw} approximate pathwidth within a~factor of~$O(\text{OPT}\sqrt{\log\text{OPT}})$, and Czerwi{\'n}ski et al.~\cite{cnp} approximate treedepth within~$O(\text{OPT}\log^{3/2}\text{OPT})$.
Both bounds also hold with the input treewidth in place of~$\text{OPT}$.

On~$n$-vertex graphs, treewidth, branchwidth, and carving-width therefore admit an~$O(\sqrt{\log n})$-approximation.
Arora, Rao, and Vazirani~\cite{arv} obtained this ratio for \textsc{Uniform Sparsest Cut}.
\textsc{Minimum Linear Arrangement}~\cite{fl,chkr} and \textsc{Interval Graph Completion}, counting all edges of the interval supergraph~\cite{chkr}, admit a~ratio of~$O(\sqrt{\log n}\log\log n)$.
For pathwidth and cutwidth, Bansal, Katzelnick, and Schwartz~\cite{bks} obtained a~ratio of~$\log^{1+o(1)}n$.
Anand~\cite{anand} improved both ratios to~$O(\log n)$ and obtained the same guarantee for treedepth.
R{\"a}cke~\cite{racke} obtained an~$O(\log n)$-approximation for \textsc{Minimum Bisection}.

For each prefix of a~vertex order, count the edges joining it to the remaining vertices.
\textsc{Minimum Linear Arrangement} minimizes the sum of these counts over all orders, and \textsc{Minimum Bisection} minimizes the count at the prefix of size~$\lfloor n/2\rfloor$.
Wu et al.~\cite[Theorem~4.1]{wapl} derive a~gap for these two objectives from the SSEH reduction of Raghavendra, Steurer, and Tulsiani~\cite{rst}.
For arbitrarily small fixed~$\varepsilon>0$, the yes case admits a~vertex order in which $O(\varepsilon |E(G)|)$ edges leave each prefix.
In the no case, every cut with at~least~$|V(G)|/10$ vertices on each side has $\Omega(\sqrt{\varepsilon}\,|E(G)|)$ crossing edges.
Yamazaki~\cite{yamazaki} observed that ruling out all constant ratios for treewidth also rules them out for branchwidth, carving-width, and clique-width.

\section{Preliminaries}\label{sec:prelim}

\paragraph{Graph notation and definitions.}
All graphs are finite and undirected.
For a~graph~$G$, write~$V(G)$ and~$E(G)$ for its vertex and edge sets, and~$\Delta(G)$ for its maximum degree.
A~graph is \emph{subcubic} if~$\Delta(G)\leqslant 3$ and \emph{cubic} if every vertex has degree $3$.
A~graph is \emph{bipartite} if its vertices can be partitioned into two sets with one end of every edge in each set.
The \emph{bipartite double cover} of~$G$ has two copies~$v_0,v_1$ of each vertex~$v$ and two edges~$u_0v_1,u_1v_0$ for each edge~$uv$ of~$G$.
For a~vertex~$x$, its \emph{neighborhood}~$N(x)$ is the set of its neighbors, and its \emph{closed neighborhood} is~$N[x]:=N(x)\cup\{x\}$.
The \emph{line graph} of~$G$ has vertex set~$E(G)$, with two edges adjacent when they share an endpoint.
A~set~$S\subseteq V(G)$ defines a~\emph{cut} $(S,\setcomplement{S})$, where~$\setcomplement{S}:=V(G)\setminus S$.
An edge \emph{crosses} the cut if its endpoints lie on opposite sides.
We call the crossing edges the \emph{edges of the cut} and their set~$\partial S$ the \emph{edge boundary} of~$S$.
In a~multigraph we count edges with multiplicity.
For edge weights~$w$, the \emph{weight} of an edge set~$F$ is~$w(F):=\sum_{e\in F}w(e)$.
The \emph{size} of the cut is~$|\partial S|$, and its \emph{weight} is~$w(\partial S)$.
A~graph has \emph{edge expansion} at~least~$\gamma$ if $|\partial S|\geqslant\gamma\min\{|S|,|\setcomplement{S}|\}$ for every~$S\subseteq V(G)$.

\paragraph{\textsc{Sparsest Cut}.}
The input consists of a~graph with nonnegative edge weights and a~nonnegative \emph{demand}~$d_{uv}$ for each unordered pair of distinct vertices.
The demand separated by~$S$ is~$d(S,\setcomplement{S}):=\sum_{u\in S,\,v\in\setcomplement{S}}d_{uv}$.
When this demand is positive, the \emph{value} of the cut is \[ \val(S):=\frac{w(\partial S)}{d(S,\setcomplement{S})}. \]
\emph{\textsc{Sparsest Cut}} asks for a~cut of minimum value among those with positive separated demand.
In \emph{\textsc{Uniform Sparsest Cut}} every pair has unit demand, so~$d(S,\setcomplement{S})=|S||\setcomplement{S}|$ and the minimum is over nonempty proper subsets of~$V(G)$.

\paragraph{Cartesian product and power.}
The \emph{Cartesian product}~$G\square H$ has vertex set~$V(G)\times V(H)$.
Vertices $(g,h)$ and $(g',h')$ are adjacent if and only if either~$g=g'$ and~$hh'\in E(H)$, or~$h=h'$ and~$gg'\in E(G)$.
The \emph{Cartesian power}~$G^{\square d}$ is the product of~$d$ copies of~$G$.
Fixing all but one coordinate gives a~copy of~$G$.

\paragraph{Treewidth, pathwidth, and treedepth.}
A~\emph{tree decomposition} of~$G$ consists of a~tree~$T$ and a~\emph{bag}~$B_t\subseteq V(G)$ for each node~$t\in V(T)$ such that \textup{(i)}~each edge of~$G$ has both ends in some bag and \textup{(ii)}~for each~$v\in V(G)$, the nodes~$t$ with~$v\in B_t$ induce a~nonempty connected subtree of~$T$.
\emph{Treewidth} $\tw(G)$ is the minimum, over such decompositions, of the largest bag size minus $1$.
\emph{Pathwidth} $\pw(G)$ restricts the tree to a~path.
An \emph{elimination forest} is a~rooted forest with vertex set~$V(G)$ in which the ends of every edge of~$G$ are comparable in the ancestor order.
\emph{Treedepth} $\td(G)$ is the minimum height of such a~forest, counting the vertices on a~longest root-to-leaf path.

\paragraph{Vertex orders.}
For an order~$v_1,\ldots,v_n$ of~$V(G)$, its~$i$-th \emph{prefix} is~$S_i:=\{v_1,\ldots,v_i\}$.
Set~$c_i:=|\partial S_i|$ for~$0\leqslant i\leqslant n$.
\emph{Cutwidth} $\cutw(G)$ minimizes $\max_i c_i$ over all orders.
\emph{\textsc{Minimum Linear Arrangement}} minimizes $\sum_{i=1}^{n-1}c_i$, and \emph{\textsc{Minimum Bisection}} minimizes~$c_{\lfloor n/2\rfloor}$.

\paragraph{Branch decompositions.}
A~\emph{branch decomposition} of a~finite set is an unrooted subcubic tree whose leaves are in bijection with the elements of the set.
Each tree edge partitions the set into two sides.
For a~given cut function, the \emph{width} of the decomposition is its maximum value over the tree edges.
Minimizing this width over all such trees gives a~parameter determined by the leaf set and cut function.
\emph{Branchwidth} $\bw(G)$ uses leaf set~$E(G)$ and counts the vertices incident with an edge on each side of the cut.
A~\emph{carving decomposition} uses leaf set~$V(G)$ and counts the edges crossing the cut.
The minimum width of such a~decomposition is the \emph{carving-width}.

Rank-width, boolean-width, mim-width, and sim-width also use leaf set~$V(G)$.
Across a~cut $(S,\setcomplement{S})$, \emph{rank-width} takes the rank over $\mathbb F_2$ of the adjacency matrix with rows~$S$ and columns~$\setcomplement{S}$.
\emph{Boolean-width} takes the base-$2$ logarithm of the number of distinct sets $\bigcup_{x\in X}(N(x)\cap\setcomplement{S})$ for~$X\subseteq S$.
An \emph{induced matching} is a~matching whose endpoints span no other edges.
\emph{Mim-width} takes the maximum size of an induced matching in the bipartite graph of crossing edges.
For \emph{sim-width}, the chosen crossing edges must form an induced matching in the whole graph.
The \emph{linear} versions of rank-width, boolean-width, mim-width, and sim-width minimize the maximum of the same cut measure over the prefixes of a~vertex order.
\emph{Clique-width} is the fewest labels needed to build~$G$ by creating labeled vertices, taking disjoint unions, adding every edge between two distinct label classes, and relabeling a~class.
For \emph{linear clique-width}, each disjoint union adds a~single vertex to the graph built so far.

\section{The \textsc{Uniform Sparsest Cut} instances}\label{sec:cut-instances}

The balanced cut and the lower bound on cut values below come from the reduction to \textsc{Uniform Sparsest Cut}~\cite[Sections~8.2--8.4]{openai}.
We reweight the graph to bound its total edge weight in terms of~$h$ alone, as needed for the Cartesian power in~\cref{lem:power}.

\begin{lemma}\label{lem:base}
For each fixed integer~$h\geqslant1$, a~polynomial-time reduction maps each $3$-CNF formula to an instance of \textsc{Uniform Sparsest Cut} on a~graph~$J$ with~$\nu\geqslant2$ vertices, unit demands, and nonnegative rational edge weights.
The total edge weight is bounded by a~constant~$W$ depending only on~$h$.
\begin{itemize}
  \item If the formula is satisfiable, $J$ has a~cut of weight at~most~$1$ with at~least~$\eta\nu$ vertices on each side, where~$\eta:=1/40000$.
  \item If the formula is unsatisfiable, $\val(S)\geqslant h/\nu^2$ for every~$\varnothing\ne S\subsetneq V(J)$.
\end{itemize}
\end{lemma}

\begin{proof}
We use the reduction from $3$-CNF satisfiability to \textsc{Uniform Sparsest Cut} in~\cite[Theorem~1.1]{openai} and follow the notation of its proof.
Take the approximation factor~$C:=22h$ and set~$C':=C+1$.
The display preceding~(121) in~\cite[Section~8, p.~43]{openai} gives~$\kappa=C'A_0=10^{12}(22h+1)>22h$.
The resulting graph comes with a~partition of its vertices and one designated \emph{representative} in each part.
Keep only the edges between different parts and divide their weights by~$22$.
All retained edges join representatives, and their total weight is bounded in terms of~$h$~\cite[Proposition~7.1, Lemma~8.1 and~(126)]{openai}.
Only retained edges can cross a~cut whose sides are unions of parts.
In the satisfiable case, one such cut has weight at~most~$1$ and at~least~$\eta\nu$ vertices on each side~\cite[Section~8.3]{openai}.
In the unsatisfiable case, every union~$U$ of parts satisfies $w(\partial U)\geqslant h|U|(\nu-|U|)/\nu^2$~\cite[Section~8.4]{openai}.

To obtain~$J$, join each vertex other than a~representative to the representative of its part by an edge of weight~$h/\nu$.
These edges have total weight at~most~$h$, and none crosses the balanced cut.
In the unsatisfiable case, fix~$S\subseteq V(J)$ and start with the union of the parts whose representatives lie in~$S$.
Move the vertices that must change sides, one at a~time, to obtain~$S$.
Each move adds exactly one crossing edge of weight~$h/\nu$ and can separate at~most~$\nu-1$ new vertex pairs.
The required lower bound on the cut weight thus increases by at~most~$h(\nu-1)/\nu^2\leqslant h/\nu$, so it holds after each move.
\end{proof}

We call~$J$ \emph{positive} if its input formula is satisfiable and \emph{negative} otherwise.

\section{Hierarchy of cuts in a~Cartesian power}

Let~$T$ be a~\emph{rooted binary tree} with leaf set~$V(G)$, in which every internal node has two children.
Write~$L(u)$ for the \emph{leaf set} of the subtree rooted at~$u$.
For an internal node~$u$ with children~$v$ and~$w$, let~$E_u$ consist of the edges with one end in~$L(v)$ and the other in~$L(w)$.
Each edge belongs to exactly one such set, at the least common ancestor of its endpoints.
The \emph{branch} to a~leaf~$x$ is the path from the root to~$x$.
Write~$B_T(x)$ for the nodes on this path other than~$x$.

\begin{lemma}\label{lem:power}
For fixed~$h$, a~polynomial-time algorithm transforms the graph~$J$ of~\cref{lem:base}, with balance constant~$\eta:=1/40000$, into a~loopless multigraph~$M$ on~$n\geqslant h$ vertices such that
\begin{itemize}
  \item if~$J$ is positive, there is a~rooted binary tree~$T$ with leaf set~$V(M)$ satisfying \begin{equation}\label{eq:branch} \sum_{u\in B_T(x)} |E_u|\leqslant (1/\eta+2)n^2 \qquad\text{for every }x\in V(M), \end{equation}
  \item and if~$J$ is negative, $|\partial S|\geqslant h|S|(n-|S|)$ for every~$S\subseteq V(M)$.
\end{itemize}
\end{lemma}

\begin{proof}
We construct~$M$ by rounding the edge weights of a~Cartesian power of~$J$.
Set~$\nu:=|V(J)|$ and~$q:=1-\eta$.
Choose an integer~$d\geqslant1$ with $2^d\geqslant h$ and~$dWq^{d-1}\leqslant1$, where~$W$ is the bound on the total edge weight in \cref{lem:base}.
Since~$q<1$, such a~$d$ exists and depends only on~$h$.
In the Cartesian power~$J^{\square d}$, an edge changing one coordinate along~$e\in E(J)$ has weight~$w(e)/\nu^{d-1}$.
The number of vertices is~$n:=\nu^d$, which is at~least~$h$ since~$\nu\geqslant2$.

If~$J$ is positive, let~$S_\ast\subset V(J)$ be one side of the balanced cut of~\cref{lem:base}.
We construct~$T$ from the root down as in~\cref{fig:coordinate-splits}.
The leaf set at the root is~$V(J)^d$, the set of all tuples~$x=(x_1,\ldots,x_d)$.
At each node~$u$ of depth~$j<d$, create two children with leaf sets \[ \{x\in L(u) : x_{j+1}\in S_\ast\} \qquad\text{and}\qquad \{x\in L(u) : x_{j+1}\notin S_\ast\}. \]

\begin{samepage}
\begin{claim}\label{clm:split-weight}
At every node~$u$ of depth~$j<d$, the split has weight \[ w(E_u)=\frac{|L(u)|}{n}\,w(\partial_J S_\ast)\leqslant q^j. \]
\end{claim}

\begin{proofclaim}
Group the tuples in~$L(u)$ that agree outside coordinate~$j+1$.
This coordinate ranges over all~$\nu$ vertices of~$J$, so each group induces a~copy of~$J$ and there are~$|L(u)|/\nu$ groups.
Every edge of~$E_u$ changes coordinate~$j+1$, and the edges of~$E_u$ in each copy correspond exactly to~$\partial_J S_\ast$.
Each copy therefore contributes~$w(\partial_J S_\ast)/\nu^{d-1}$, giving the equality since~$n=\nu^d$.
Each of the first~$j$ coordinates ranges over a~side of size at~most~$q\nu$, so~$|L(u)|\leqslant(q\nu)^j\nu^{d-j}=nq^j$.
The inequality follows because~$w(\partial_J S_\ast)\leqslant1$ by~\cref{lem:base}.
\end{proofclaim}
\end{samepage}

At a~node~$u$ of depth~$d$, all coordinates are restricted.
For each coordinate, at~most $(q\nu)^{d-1}$ choices of the other entries occur in~$L(u)$.
For each such choice, the corresponding tuples in~$L(u)$ induce a~subgraph of one copy of~$J$ and hence span edges of total weight at~most~$W/\nu^{d-1}$.
Thus the edges inside~$L(u)$ have total weight at~most~$dWq^{d-1}\leqslant1$ by the choice of~$d$.
Continue splitting each such set in two until each leaf represents a~single tuple.
Each edge inside~$L(u)$ is counted only at the split separating its endpoints.
Together with~\cref{clm:split-weight}, this bounds the weight along any branch by~$\sum_{j=0}^{d-1}q^j+dWq^{d-1}\leqslant 1/\eta+1$.

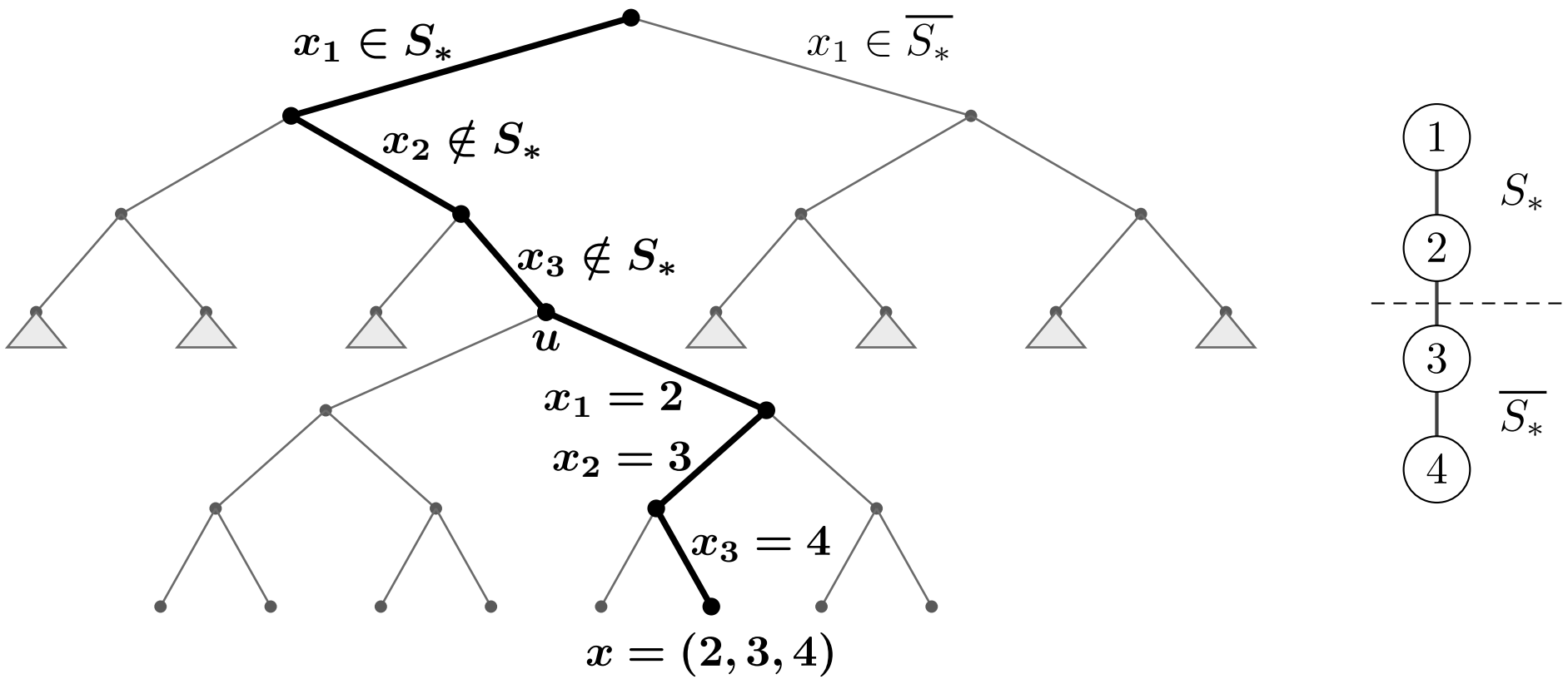
\begin{figure}[H]
\centering
{\begin{tikzpicture}[tuple diagram]
  \drawthreeleveltree{split}{10.8}{.78}
  \foreach \index in {0,1,2,4,5,6,7} {
    \foldedsubtree{split-3-\index}
  }
  \begin{scope}[shift={(split-3-3)}]
    \drawthreeleveltree{refine}{7}{.78}
  \end{scope}
  \marktreebranch{split}{0}{1}{3}
  \marktreebranch{refine}{1}{2}{5}

  \path (split-0-0) -- node[midway,above left,inner sep=1pt] {$\bm{x_1\in S_\ast}$} (split-1-0);
  \path (split-0-0) -- node[midway,above right,inner sep=1pt] {$x_1\in\setcomplement{S_\ast}$} (split-1-1);
  \path (split-1-0) -- node[midway,above right,inner sep=1pt] {$\bm{x_2\notin S_\ast}$} (split-2-1);
  \path (split-2-1) -- node[pos=.43,right=4pt,inner sep=0pt] {$\bm{x_3\notin S_\ast}$} (split-3-3);
  \node[below=4pt,inner sep=0pt] at (split-3-3) {$\bm{u}$};
  \path (refine-0-0) -- node[pos=.65,below left,inner sep=1pt] {$\bm{x_1=2}$} (refine-1-1);
  \path (refine-1-1) -- node[midway,left=4pt,inner sep=0pt] {$\bm{x_2=3}$} (refine-2-2);
  \path (refine-2-2) -- node[pos=.36,right=3pt,inner sep=0pt] {$\bm{x_3=4}$} (refine-3-5);
  \node[below=2pt] at (refine-3-5) {$\bm{x=(2,3,4)}$};

  \begin{scope}[shift={(6.4,-.95)},y=.88cm]
    \draw[black!75,line width=.8pt] (0,0) -- (0,-3);
    \draw[densely dashed] (-.52,-1.5) -- (1.03,-1.5);
    \foreach \i in {1,...,4}
      \node[tree number] at (0,{1-\i}) {$\i$};
    \node[anchor=west] at (.36,-.5) {$S_\ast$};
    \node[anchor=west] at (.36,-2.5) {$\setcomplement{S_\ast}$};
  \end{scope}
\end{tikzpicture}
}
\caption{The marked branch in the Cartesian cube of~\mbox{$1$--$2$--$3$--$4$}.
Splits by~$S_\ast:=\{1,2\}$ contribute~\mbox{$1+1/2+1/4\leqslant1/\eta$}, and splits below~$u$ add~\mbox{$(4+2+1)/16\leqslant1$}.}
\label{fig:coordinate-splits}
\end{figure}

If~$J$ is negative, fix~$S\subseteq V(J)^d$.
For each copy~$Q$ of~$J$ obtained by fixing all but one coordinate, set~$t_Q:=|S\cap V(Q)|$.
The cut in~$Q$ separates~$t_Q(\nu-t_Q)$ pairs, so its weight before scaling is at~least~$h\,t_Q(\nu-t_Q)/\nu^2$ by~\cref{lem:base}.
Each edge of~$J^{\square d}$ belongs to exactly one such copy.
Scaling by $1/\nu^{d-1}$ and summing gives \[ w(\partial S)\geqslant \frac{h}{\nu^{d+1}}\sum_Q t_Q(\nu-t_Q). \]
To lower-bound this sum, take arbitrary~$x,y\in V(J)^d$ and set \[ z_i:=(y_1,\ldots,y_i,x_{i+1},\ldots,x_d) \qquad(0\leqslant i\leqslant d). \]
For each ordered pair~$(x,y)$, count one triple~$(x,y,i)$ for every step~$i$ with~$z_{i-1}\in S$ and~$z_i\notin S$.
The common entries outside coordinate~$i$ determine the copy~$Q$ containing~$z_{i-1}$ and~$z_i$.
In~$Q$ there are~$t_Q$ choices for~$z_{i-1}$ and~$\nu-t_Q$ for~$z_i$.
Only the first~$i-1$ entries of~$x$ and the last~$d-i$ entries of~$y$ then remain free, so the copy contributes exactly~$\nu^{d-1}t_Q(\nu-t_Q)$ triples (see~\cref{fig:coordinate-changes}).

Every chain from~$S$ to~$\setcomplement{S}$ leaves~$S$ at~least once, so~$\nu^{d-1}\sum_Q t_Q(\nu-t_Q)\geqslant |S|(n-|S|)$.
Substituting this bound in the inequality for~$w(\partial S)$ and using~$n=\nu^d$ gives \[ w(\partial S)\geqslant \frac{h}{\nu^{d+1}}\frac{|S|(n-|S|)}{\nu^{d-1}} = h\,\frac{|S|(n-|S|)}{n^2}. \]
For a~cut~$U\times V(J)^{d-1}$, the fraction of tuples on this side is~$|U|/\nu$, and the~$\nu^{d-1}$ copies of~$\partial_J U$ together have exactly the weight of the original cut.

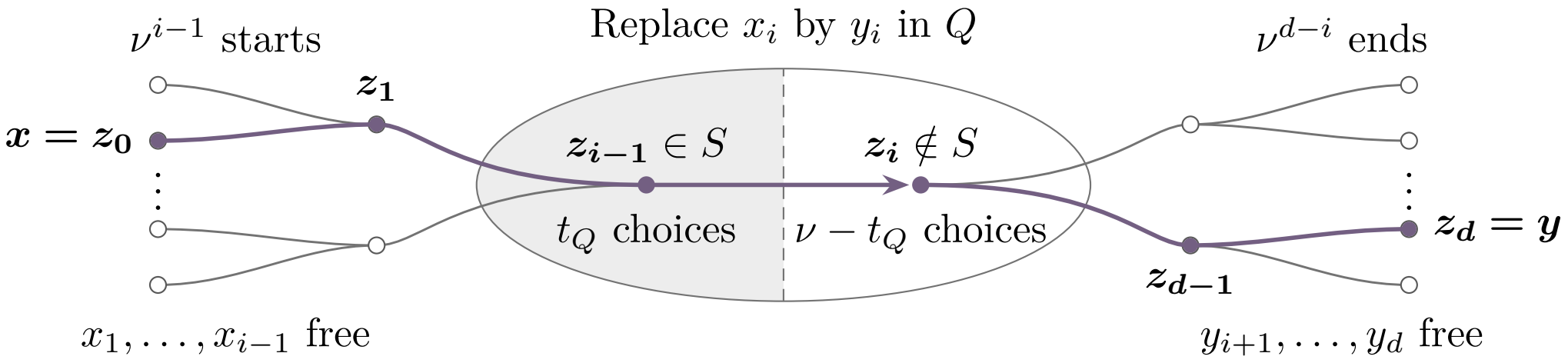
\begin{figure}[htbp]
\centering
{\begin{tikzpicture}[tuple diagram,
    route/.style={draw=black!55, line width=.55pt},
    marked route/.style={draw=figureViolet, line width=1.05pt},
    state/.style={circle, draw=black!65, fill=white, inner sep=1.4pt}]
  \coordinate (before) at (-1.18,0);
  \coordinate (after)  at ( 1.18,0);
  \begin{scope}
    \clip (0,0) ellipse[x radius=2.64cm,y radius=1cm];
    \fill[black!7] (-2.64,-1) rectangle (0,1);
    \draw[black!55,densely dashed] (0,-1) -- (0,1);
  \end{scope}
  \draw[black!55] (0,0) ellipse[x radius=2.64cm,y radius=1cm];
  \node[above=2pt] at (0,1) {Replace~$x_i$ by~$y_i$ in~$Q$};

  \newcommand{\outerstep}[2]{(5.38,{#1}) .. controls (4.68,{#1}) and (4.15,{#2}) .. (3.5,{#2})}
  \newcommand{\middlesteps}[1]{(3.5,{#1}) .. controls (3.10,{#1}) and (2.84,0) .. (1.18,0)}
  \foreach \side/\chosen in {-1/1,1/-1} {
    \begin{scope}[xscale=\side]
      \foreach \row in {-1,1} {
        \foreach \offset in {.38,.86} {
          \draw[route] \outerstep{\row*\offset}{\row*.52};
          \node[state] at (5.38,{\row*\offset}) {};
        }
        \draw[route] \middlesteps{\row*.52};
        \node[state] at (3.5,{\row*.52}) {};
      }
      \node[inner sep=0pt] at (5.38,.05) {$\vdots$};
      \draw[marked route] \outerstep{\chosen*.38}{\chosen*.52};
      \draw[marked route] \middlesteps{\chosen*.52};
      \fill[figureViolet] (5.38,{\chosen*.38}) circle[radius=1.8pt]
                   (3.5,{\chosen*.52}) circle[radius=1.8pt];
    \end{scope}
  }
  \draw[marked route,-{Stealth[length=2.3mm]},shorten >=2.8pt] (before) -- (after);
  \foreach \tip/\statelabel/\choices in {before/{\bm{z_{i-1}}\in S}/{t_Q},
                                         after/{\bm{z_i}\notin S}/{\nu-t_Q}} {
    \fill[figureViolet] (\tip) circle[radius=2.1pt];
    \node[anchor=base] at ([yshift=7pt]\tip) {$\statelabel$};
    \node[anchor=base] at ([yshift=-14pt]\tip) {$\choices$ choices};
  }
  \node[left=2pt]  at (-5.38,.38) {$\bm{x=z_0}$};
  \node[above=2pt] at (-3.5,.52)  {$\bm{z_1}$};
  \node[below=2pt] at (3.5,-.52)  {$\bm{z_{d-1}}$};
  \node[right=2pt] at (5.38,-.38) {$\bm{z_d=y}$};
  \node[above=2pt] at (-4.8,.94) {$\nu^{i-1}$ starts};
  \node[above=2pt] at ( 4.8,.94) {$\nu^{d-i}$ ends};
  \node[below=2pt] at (-4.8,-.94) {$x_1,\ldots,x_{i-1}$ free};
  \node[below=2pt] at ( 4.8,-.94) {$y_{i+1},\ldots,y_d$ free};
\end{tikzpicture}
}
\caption{The free entries give~\mbox{$\nu^{i-1}\nu^{d-i}=\nu^{d-1}$} chains through the marked exit, including any that left~$S$ before step~$i$.}
\label{fig:coordinate-changes}
\end{figure}

Set~$V(M):=V(J)^d$ and~$s:=n^2$.
If two distinct tuples are joined in~$J^{\square d}$ by edges of total weight~$b$, join them in~$M$ by $\lceil sb\rceil$ parallel edges.
Every cut now has size at~least~$s$ times its weight in the product.
Rounding adds less than $1$ per pair, hence less than~$s$ in total.
This proves \cref{eq:branch}.
The product has total edge weight at~most~$dW$, so~$M$ has at~most~$s(dW+1)$ edges.
\end{proof}

\section{Cubic bipartite graphs}

We replace each vertex of~$M$ by a~copy of the same subcubic bipartite graph, with two vertices of degree~$2$ reserved for each incident edge.
Equal copy sizes ensure that a~union of copies contains the same fraction of vertices as its index set in~$M$.

\begin{lemma}\label{lem:expander}
There are a~positive integer~$c$ and a~constant~$\gamma>0$ such that for each integer~$b\geqslant1$ one can construct in time polynomial in~$b$ a~simple subcubic bipartite graph~$F$ with at~most~$cb$ vertices, minimum degree~$2$, and edge expansion at~least~$\gamma$.
The vertices of degree~$2$ induce a~disjoint union of at~least~$b+2$ edges.
\end{lemma}

\begin{proof}
Take a~cubic bipartite expander~$D$ on~$O(b)$ vertices with at~least~$b+2$ edges and edge expansion at~least an absolute~$\gamma_0>0$.
For a~deterministic construction, take the bipartite double cover of a~cubic graph from Alon~\cite[Theorem~1.3]{alon} with all nontrivial eigenvalues of absolute value at~most some fixed~$\lambda<3$.
The double cover has the eigenvalues of the original graph and their negatives, so its second largest eigenvalue is at~most~$\lambda$.
Replace each edge of~$D$ by a~path of length~$3$.
Bipartiteness is preserved, and the vertices of degree~$2$ induce precisely the middle edges of these paths.
Set~$m:=|V(D)|$.
The resulting graph has $4m$ vertices.

To check expansion, fix~$U\subseteq V(F)$ and group each original vertex with its three new neighbors.
Set~$t:=|\partial_F U|$ and~$U_0:=U\cap V(D)$.
The paths for distinct edges are edge-disjoint, so $|\partial_D U_0|\leqslant t$.
At~most~$t$ groups meet both sides of~$U$, since the groups are connected and disjoint.
It follows that \[ \min\{|U|,|V(F)\setminus U|\} \leqslant 4\min\{|U_0|,m-|U_0|\}+4t \leqslant 4\left(1+\frac{1}{\gamma_0}\right)t .\qedhere \]
\end{proof}

\begin{proposition}\label{prop:gap}
There are constants~$C\in\mathbb N$ and~$\delta>0$ such that, for each fixed integer~\mbox{$h\geqslant1$}, a~polynomial-time algorithm transforms the multigraph~$M$ obtained from~$J$ in~\cref{lem:power}, with~$s:=|V(M)|^2$, into a~simple cubic bipartite graph~$G$ for which
\begin{itemize}
  \item if~$J$ is positive, there is a~rooted binary tree~$T$ with leaf set~$V(G)$ in which every leaf~$x$ satisfies~$\sum_{u\in B_T(x)}|E_u|\leqslant Cs$,
  \item and if~$J$ is negative, $|\partial S|\geqslant\delta hs\,p(1-p)$ for every~$S\subseteq V(G)$, where~$p:=|S|/|V(G)|$.
\end{itemize}
\end{proposition}

\begin{proof}
Apply \cref{lem:expander} with~$b:=\max\{s,\Delta(M)\}$ and set~$\ell:=|V(F)|$.
Replace each vertex~$x$ of~$M$ by a~copy~$F_x$ of~$F$, using the same left and right sides of the bipartition in every copy.
For each edge incident with~$x$, reserve a~distinct pair of adjacent vertices of degree~$2$ in~$F_x$.
For an edge~$xy$ of~$M$, join the left vertex of its pair in~$F_x$ to the right vertex of its pair in~$F_y$, and the right vertex in~$F_x$ to the left vertex in~$F_y$.
This also handles parallel edges.
Each~$F_x$ has at~least~$b+2$ pairs.
The edges incident with~$x$ use at~most~$b$ of them, leaving at~least~$2$ unused.
Order the unused pairs cyclically and join the left vertex of each pair to the right vertex of the next.
Each such edge is new because its endpoints lie on distinct edges of the induced matching in~$F_x$.
This gives a~simple cubic bipartite graph on~$n\ell$ vertices in polynomial time.

If~$J$ is positive, every edge incident with~$x$ is counted on the branch~$B_T(x)$ in~\cref{eq:branch}.
Thus~$\Delta(M)\leqslant\beta s$ and~$\ell\leqslant c\beta s$, where~$\beta:=1/\eta+2$.
Replace each leaf~$x$ by a~rooted binary tree with leaf set~$V(F_x)$.
Each original split counts two edges for each edge it counted in~$M$.
The splits in the tree replacing~$x$ count each edge of~$G$ with both ends in~$F_x$ once, at the least common ancestor of its endpoints.
Since~$G$ is cubic, the~$\ell$ vertices of~$F_x$ span at~most~$3\ell/2$ edges.
Thus~$C:=\beta(2+2c)$ suffices.

If~$J$ is negative, fix~$S\subseteq V(G)$ and round it to whole copies by majority, breaking ties arbitrarily.
Let~$R\subseteq V(M)$ index the copies included, and let~$j$ be the number of vertices that change sides.
Set~$z:=|R|/n$ and~$t:=|\partial_G S|$.
Within each copy the number of vertices moved is the size of the smaller side, so summing the expansion bound in~\cref{lem:expander} over the copies gives~$\gamma j\leqslant t$.
Each changed vertex is incident with at~most one edge between copies.
In the rounded cut there are exactly $2|\partial_M R|$ such edges, so \[ sh\,z(1-z)\leqslant |\partial_M R|\leqslant (t+j)/2 . \]
Also $|p-z|\leqslant j/(n\ell)$.
Since~$n\geqslant h$ and~$\ell\geqslant b\geqslant s$, we have~$sh|p-z|\leqslant j$.
Using $|p(1-p)-z(1-z)|=|p-z||1-p-z|\leqslant |p-z|$ gives \[ sh\,p(1-p)\leqslant sh\,z(1-z)+j\leqslant t+2j \leqslant (1+2/\gamma)t . \]
This proves the claim with~$\delta:=(1+2/\gamma)^{-1}$.
\end{proof}

\section{From cuts to widths}\label{sec:decompositions}

In the satisfiable case, reading the leaves of the tree in~\cref{prop:gap} from left to right bounds cutwidth, and recursively deleting endpoints of edges joining the two child leaf sets bounds treedepth.
For the converse, every tree decomposition has a~bag meeting every edge crossing some cut with at~least~$|V(G)|/3$ vertices on each side.
In the unsatisfiable case~$\Omega(hs)$ edges cross this cut, so the bag contains $\Omega(hs)$ vertices because~$G$ is cubic.

\begin{proof}[Proof of \cref{thm:main}]
Let~$C$ and~$\delta$ be the constants of~\cref{prop:gap}.
For the given ratio~$r>1$, fix an integer~$h>\frac{27}{2\delta}\bigl(r(C+1)+1\bigr)$.
Apply the reduction with this~$h$ and set~$k:=Cs+1$.
In the satisfiable case order the leaves of the tree in \cref{prop:gap} from left to right.
For any proper prefix, let~$x$ be the first leaf outside it (see~\cref{fig:prefix-cut}).
The least common ancestor of the ends of each crossing edge lies on the path to~$x$, since the leaves below any node are consecutive.
The cutwidth of this order is therefore at~most~$k-1$.

For treedepth, construct an elimination forest recursively.
At each internal node~$u$, select one endpoint of each remaining edge in~$E_u$.
Arrange the distinct selected vertices in a~chain and delete them.
Recurse on the remaining vertices below each child and attach the resulting forests below the chain.
If the chain is empty, take their disjoint union.
At a~leaf at~most one vertex remains.
On any branch of the resulting forest, the splits lie on one branch of the original tree.
Each split~$u$ adds at~most $|E_u|$ vertices, so the height is at~most~$k$.

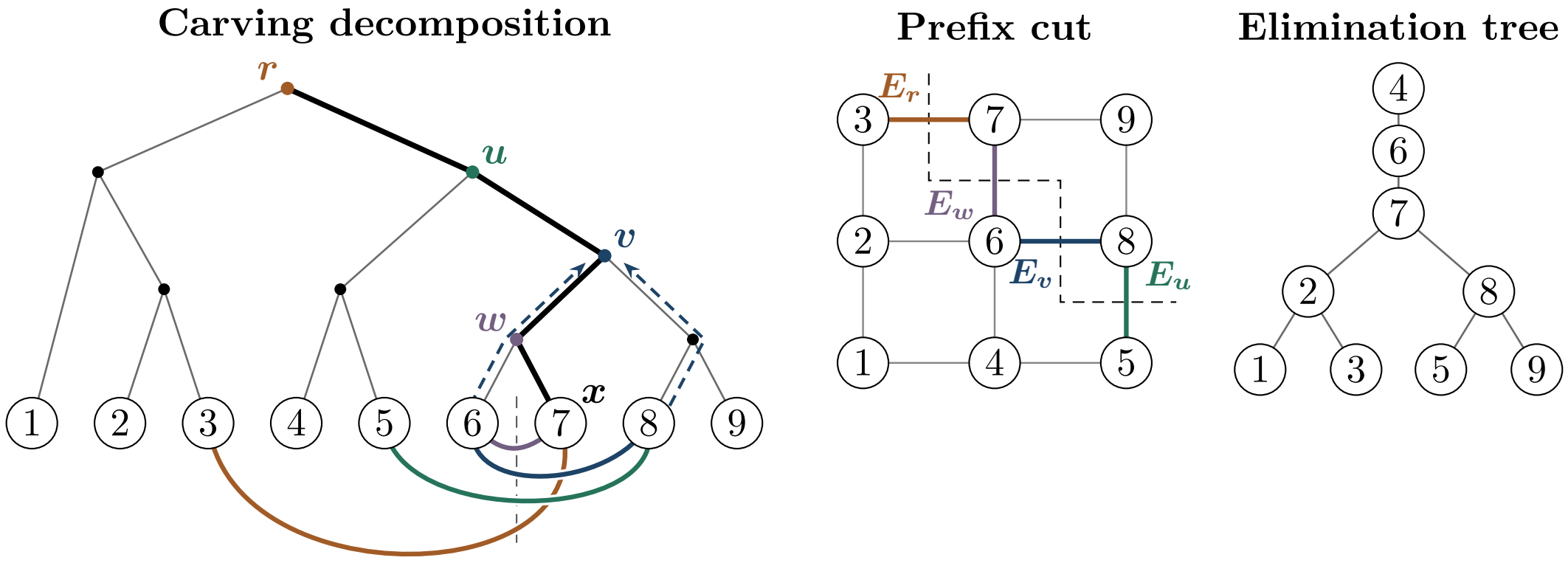
\begin{figure}[htbp]
\centering
{\begin{tikzpicture}[tuple diagram,
    vertex/.style={tree number,minimum size=13pt},
    crossing/.style={line width=1.2pt,line cap=round},
    trace/.style={draw=cutv,densely dashed,line width=.8pt,
      -{Stealth[length=1.5mm]},shorten >=2.5pt}]
  \definecolor{cutr}{HTML}{A15B26}
  \definecolor{cutu}{HTML}{26735B}
  \colorlet{cutv}{link}
  \colorlet{cutw}{figureViolet}
  \def\cutedges{3/7/r/-83/-74/1.30/above/.28,
                5/8/u/-85/-78/1.02/right/.72,
                6/8/v/-98/-118/1.10/below/.28,
                6/7/w/-50/-137/1.35/left/.30}
  \begin{scope}[x=.79cm,y=.75cm]
    \node[figure heading] at (4,.75) {Carving decomposition};
    \foreach \i in {1,...,9}
      \coordinate (split-\i) at ({\i-1},-4);
    \foreach \id/\xx/\yy in {r/2.9/0,left/.75/-1,u/5/-1,pairA/1.5/-2.4,
        pairB/3.5/-2.4,v/6.5/-2,w/5.5/-3,t/7.5/-3}
      \coordinate (split-\id) at (\xx,\yy);
    \foreach \parent/\child in {r/left,r/u,left/1,left/pairA,pairA/2,pairA/3,
        u/pairB,u/v,pairB/4,pairB/5,v/w,v/t,w/6,w/7,t/8,t/9}
      \draw[tree edge] (split-\parent) -- (split-\child);
    \draw[marked branch] (split-r) -- (split-u) -- (split-v) -- (split-w) -- (split-7);
    \foreach \id in {left,pairA,pairB,t}
      \fill (split-\id) circle[radius=1.5pt];
    \draw[black!65,densely dashed] (5.5,-3.68) -- (5.5,-5.43);
    \foreach \first/\last/\ancestor/\outangle/\inangle/\curvature/\side/\pos in \cutedges
      \draw[crossing,draw=cut\ancestor,preaction={draw=white,line width=2.5pt}]
        (split-\first) to[out=\outangle,in=\inangle,looseness=\curvature] (split-\last);
    \foreach \leaf/\parent/\offset in {6/w/-3pt,8/t/3pt}
      \draw[trace] ([xshift=\offset]split-\leaf) -- ([xshift=\offset]split-\parent)
        -- ([xshift=\offset]split-v);
    \foreach \id/\side in {r/left,u/right,v/right,w/left} {
      \fill[cut\id] (split-\id) circle[radius=1.7pt];
      \node[above \side,inner sep=2pt,text=cut\id] at (split-\id) {$\bm{\id}$};
    }
    \foreach \i in {1,...,9}
      \node[vertex] at (split-\i) {$\i$};
    \node[above right=5pt,inner sep=0pt] at (split-7) {$\bm{x}$};
  \end{scope}

  \node[figure heading] at (8.63,.56) {Prefix cut};
  \begin{scope}[shift={(7.45,-2.46)},x=1.18cm,y=1.09cm]
    \foreach \i/\xx/\yy in {1/0/0,2/0/1,3/0/2,4/1/0,5/2/0,
        6/1/1,7/1/2,8/2/1,9/2/2}
      \coordinate (grid-\i) at (\xx,\yy);
    \foreach \i in {0,1,2}
      \draw[grid edge] (\i,0) -- (\i,2) (0,\i) -- (2,\i);
    \draw[densely dashed] (.5,2.38) -- (.5,1.5) -- (1.5,1.5) -- (1.5,.5) -- (2.38,.5);
    \foreach \first/\last/\ancestor/\outangle/\inangle/\curvature/\side/\pos in \cutedges
      \draw[crossing,draw=cut\ancestor] (grid-\first) --
        node[pos=\pos,\side,inner sep=4pt,font=\footnotesize,text=cut\ancestor] {$\bm{E_{\ancestor}}$} (grid-\last);
    \foreach \i in {1,...,9}
      \node[vertex] at (grid-\i) {$\i$};
  \end{scope}

  \begin{scope}[xshift=12.25cm]
    \node[figure heading] at (0,.56) {Elimination tree};
    \foreach \i/\xx/\yy in {4/0/0,6/0/-.56,7/0/-1.12,2/-.81/-1.82,8/.81/-1.82,
        1/-1.24/-2.52,3/-.38/-2.52,5/.38/-2.52,9/1.24/-2.52}
      \coordinate (elim-\i) at (\xx,\yy);
    \foreach \parent/\child in {4/6,6/7,7/2,7/8,2/1,2/3,8/5,8/9}
      \draw[tree edge] (elim-\parent) -- (elim-\child);
    \foreach \i in {1,...,9}
      \node[vertex] at (elim-\i) {$\i$};
  \end{scope}
\end{tikzpicture}
}
\caption{Each edge leaving the prefix~$\{1,\ldots,6\}$ in the Cartesian square of~\mbox{$1$--$2$--$3$} has the color of the split separating its ends.
The dashed paths meet at~$v$, so~$\{6,8\}\in E_v$.
The middle column, chosen at the root, forms the chain~\mbox{$4$--$6$--$7$} in the elimination tree.}
\label{fig:prefix-cut}
\end{figure}

For the converse, set~$N:=|V(G)|$ and take a~tree decomposition of width~$\tw(G)$.
It has a~bag~$B$ such that every component of~$G-B$ has at~most~$N/2$ vertices.
To see this, assign each vertex to a~bag containing it and take a~centroid of the resulting weighted tree.
The components of~$G-B$, together with the singletons in~$B$, partition~$V(G)$ into parts of size at~most~$N/2$.
If one part has at~least~$N/3$ vertices, take it as~$S$.
Otherwise form~$S$ by adding parts until $|S|\geqslant N/3$.
In either case~$N/3\leqslant |S|\leqslant 2N/3$.
Every edge of $\partial S$ meets~$B$.
In the unsatisfiable case, \cref{prop:gap} gives~$3(\tw(G)+1)\geqslant 3|B|\geqslant \tfrac29\delta hs$.
By the choice of~$h$ and since~$s\geqslant1$, we obtain \[ \tw(G)\geqslant \frac{2\delta hs}{27}-1 > r(C+1)s \geqslant r(Cs+1)=rk. \qedhere \]
\end{proof}

\begin{proof}[Proof of \cref{cor:layouts}]
For branchwidth the gap follows from the inequalities of Robertson and Seymour~\cite{rs}, \[ \bw(G)\leqslant\tw(G)+1 \leqslant\max\{2,\lfloor 3\bw(G)/2\rfloor\}. \]
For carving-width in the satisfiable case, take the tree of \cref{prop:gap}.
For each nonroot node~$u$, every edge of $\partial L(u)$ is counted at a~strict ancestor of~$u$.
Suppressing the root therefore gives a~carving decomposition of width at~most~$Cs$.
In any carving decomposition, take a~centroid for the unit weights on the leaves.
Its largest branch contains between $1/3$ and $1/2$ of the leaves, so the width in the unsatisfiable case is at~least $2\delta hs/9$.

Set~$N:=|V(G)|$, which is even.
The middle cut of the order from the proof of \cref{thm:main} is a~bisection of cost at~most~$Cs$.
Every bisection in the unsatisfiable case costs at~least~$\delta hs/4$.
The sum of the prefix cut sizes equals the sum of the edge lengths, since an edge of length~$j$ crosses exactly~$j$ prefixes.
In the satisfiable case this sum is at~most~$(N-1)Cs$.
In the unsatisfiable case every order has sum at~least \[ \delta hs\sum_{i=1}^{N-1}\frac{i}{N}\left(1-\frac{i}{N}\right) =\delta hs\,\frac{N^2-1}{6N}. \]

In a~subcubic graph a~cut of size~$t$ contains a~matching of size at~least~$t/24$ induced in the whole graph.
Indeed, after selecting~$xy$, discard cut edges incident with a~vertex in~$N[x]\cup N[y]$.
At~most $24$ edges are discarded per choice.
An induced matching of size~$j$ gives an identity submatrix of order~$j$ and at~least $2^j$ distinct unions of neighborhoods.
Every one of the four cut measures for rank-width, boolean-width, mim-width, and sim-width is therefore between~$t/24$ and~$t$.
The carving-width bounds above give a~gap for all four widths.
For their linear variants, at~most~$Cs$ edges leave any prefix of the order in the satisfiable case, while at~least~$\delta hs/4$ edges leave the middle prefix of every order in the unsatisfiable case.

Both clique-width and linear clique-width are at~least rank-width~\cite{os}.
In the satisfiable case, process vertices in the order of cutwidth at~most~$Cs$.
Give each earlier vertex with a~later neighbor its own label, and use a~common label for all finished vertices.
With one extra label for the incoming vertex this gives a~linear clique-width expression using at~most~$Cs+2$ labels.
Choosing~$h$ sufficiently large makes each of the gaps larger than~$r$.
\end{proof}

\paragraph{AI disclosure.}
Even though the reduction from \textsc{Uniform Sparsest Cut} to the various width parameters is not immediate, GPT-6.2 Astra confirmed that it requires a~comparatively smaller extra effort compared to the reduction in~\cite{openai}. 
The author tried to make the presentation as good as possible for human readers.

\renewcommand{\bibfont}{\raggedright}

\end{document}